\documentclass[fp, twocolumn]{jpsj3}

\usepackage{txfonts}
\usepackage{graphicx}
\usepackage{color}
\usepackage{multirow}
\usepackage{bm}

\title{First-Principles Study of Thermal Transport in C15 and C36 Laves Phases of Mg--Al--Ca Alloys}

\author{Kousuke Okamatsu$^1$ and Takao Tsumuraya$^{1,2}$\thanks{E-mail:tsumu@kumamoto-u.ac.jp}}
\inst{$^1$Graduate School of Science and Technology, 
Kumamoto University, Kumamoto 860-8555, Japan \\
$^2$Magnesium Research Center,  Light Metals Research Hub, 
Kumamoto University, Kumamoto 860-8555, Japan} 

\abst{
To clarify the phase dependence of thermal transport in
Mg--Al--Ca alloys, we investigate the electronic and lattice thermal
conductivities of two Laves phases, cubic C15 $\mathrm{CaAl_2}$
and hexagonal C36 $\mathrm{CaAl_{1.25}Mg_{0.75}}$, using
first-principles calculations.
Cluster-expansion calculations explore composition-dependent Al/Mg
ordering in the C14, C15, and C36 Laves phases.
For C15, the electron relaxation time is obtained from
density-functional perturbation theory and Wannier interpolation of
electron--phonon matrix elements and is used in the Boltzmann transport calculation.
Electrons account for approximately 90\% of the total thermal
conductivity in both phases. We decompose the electronic and lattice
contributions into heat-capacity, squared-group-velocity, and
lifetime factors. At 300~K, the total thermal conductivity of C15 is about
three times that of C36. The higher electronic thermal conductivity of
C15 is mainly attributed to its larger electron group velocities,
whereas its higher lattice thermal conductivity results from both
larger phonon group velocities and a longer effective phonon lifetime.
}

\begin{document}
\maketitle
\section{Introduction}
Mg alloys are the lightest metallic structural materials and
are attractive for reducing the weight of transportation equipment
and electronic devices.
Among them, Mg--Al--Ca alloys have attracted attention because the
addition of Ca improves the creep resistance at elevated temperatures
and the ignition resistance~\cite{Luo2012MgAlCa,Suzuki2004}.
For lightweight automotive applications, including engine components
and inverter or converter housings, high thermal conductivity is
required together with mechanical strength and heat resistance.
These properties are associated with Laves-phase intermetallic
compounds that form at grain boundaries~\cite{Suzuki2005, Pollock2010}.
Earlier industrial work by Ienaga and co-workers developed
heat-resistant Mg--Al--Ca casting alloys with high thermal
conductivity~\cite{Ienaga2018,Ienaga2020}. 

Upon heat treatment, fine plate-like C15-CaAl$_2$
precipitates can form from the supersaturated
$\alpha$-Mg matrix (hcp-Mg)~\cite{Kashiwase2020}, and the macroscopic thermal
conductivity increases~\cite{Kawamura2022,Inoue2023}. 
This increase has been
attributed mainly to the purification of the Mg matrix. However, the
measured thermal conductivity is a composite response of the $\alpha$-Mg
matrix, the eutectic C14/C36 phases, and the precipitated C15 phase.
Because these phases coexist in the microstructure, their
individual contributions cannot be separated reliably from bulk
measurements. The intrinsic thermal conductivities of the individual
Laves phases are therefore needed to clarify the role of the Laves
phases in heat transport.

The Laves phases considered in this work are $AB_2$-type
intermetallic compounds, in which Ca occupies the A sites and Al and
Mg occupy the B sites in varying proportions~\cite{Amerioun2003,Suzuki2004}.
The C14, C15, and C36 structures are polytypes of the Laves
phase that differ in the stacking sequence of their
quadruple-layer units.
In the quasi-binary $\mathrm{Ca(Al_{1-x}Mg_x)_2}$ system, the C15, C36,
and C14 Laves phases appear in sequence with increasing Mg content~\cite{Amerioun2003}.
Previous first-principles studies have investigated the electronic,
elastic, and thermodynamic properties of Mg--Al--Ca Laves
phases~\cite{Yu2009,Zhang2012,kawano2018}.
However, composition-dependent Al/Mg ordering over the full composition range and its relation to the thermal transport
of the C14, C15, and C36 Laves phases have not been clarified.

To examine the role of the constituent phases in heat transport, we calculate intrinsic thermal conductivities using first-principles calculations. 
In metals and metallic compounds, the total thermal conductivity consists of
electronic and lattice contributions~\cite{TongPRB2019}. The lattice
contribution can be calculated from the Boltzmann transport
equation (BTE) for phonons using second- and third-order interatomic force constants~\cite{Togo2015,Togo2023}. 
The second-order force constants determine the phonon dispersion,
from which the group velocities and mode heat capacities are
obtained. 
The third-order force constants govern
three-phonon scattering, from which the phonon lifetimes are
obtained. 

The electronic contribution, $\kappa_{\mathrm e}$, is obtained
from the electron BTE. 
The transport distribution function (TDF) is explicitly dependent on the electron relaxation time and the squared group-velocity component along the transport direction. 
Within the constant relaxation time approximation, the relaxation time
sets the overall scale of $\kappa_{\mathrm e}$ for a given band
structure. In previous first-principles studies, a constant relaxation
time of 10~fs was assumed for Cr-doped
$\mathrm{Mg_2Si_{1-x}Sn_x}$ and $\mathrm{Mg_4Zn_7}$~\cite{Vikram2018,Wang2023}.

Density-functional perturbation theory (DFPT) combined with Wannier interpolation provides a route to calculating state-resolved electron--phonon scattering rates and relaxation times~\cite{Giustino2007,Noffsinger2010,Lee2023}.
However, the dense $\mathbf{k}$- and
$\mathbf{q}$-point meshes needed for convergence make these
calculations computationally demanding, particularly for
intermetallic compounds with large primitive cells.

In this work, we calculate the electronic and lattice thermal
conductivities of C15 $\mathrm{CaAl_2}$ and C36
$\mathrm{CaAl_{1.25}Mg_{0.75}}$ from first principles.
The electron relaxation time of C15 is obtained from the
electron--phonon interaction using DFPT and Wannier interpolation.
To identify the origin of the conductivity difference between the
two phases, we express the electronic thermal conductivity as the
product of the electronic heat capacity, the heat-capacity-weighted
mean-square electron group velocity, and the relaxation time.
The electronic states are weighted by
$(\varepsilon-\mu)^2(-\partial f/\partial\varepsilon)$,
which selects states within a thermal energy window around the
Fermi level. 
An analogous decomposition is applied to the lattice contribution.

\section{Computational Methods}
Using first-principles methods, the total thermal conductivity was
calculated as the sum of the electronic and lattice contributions,
$\kappa=\kappa_{\mathrm e}+\kappa_{\mathrm l}$. The electronic
contribution was evaluated from the electron BTE, whereas the lattice contribution was calculated from the phonon BTE including three-phonon scattering.
The crystal structures and chemical configurations used in the
transport calculations were determined by the cluster-expansion (CE) 
calculations described in Sec.~\ref{sec:crys}.

Section~\ref{sec:kappae} presents the electronic-transport
calculations and the decomposition of $\kappa_{\mathrm e}$ into
the electronic heat capacity, the heat-capacity-weighted mean-square
electron group velocity, and the electron relaxation time.
For C15, the electron relaxation time $\tau$ was determined from the
electron--phonon interaction using the electron--phonon Wannier (EPW)
code~\cite{Noffsinger2010,Ponce2016,Lee2023}, as described in Sec.~\ref{sec:epw}. 
For C36, an electron
relaxation time of $\tau=10$~fs was assumed because the corresponding
electron--phonon calculation was computationally demanding.

In Sec.~\ref{sec:kappal}, we describe the calculation of $\kappa_{\mathrm l}$ from the
second- and third-order force constants using phono3py~\cite{Togo2015,Togo2023} and the
corresponding decomposition based on the volumetric phonon heat capacity, the
heat-capacity-weighted mean-square phonon group velocity, and the effective phonon lifetime.

First-principles calculations were performed within density functional theory (DFT) using the Quantum ESPRESSO package~\cite{Giannozzi2009,Giannozzi2017} (version 7.5). 
Version 6.8 was used to obtain the training data for the CE calculations.
The PBEsol functional~\cite{Perdew2008} was used for the exchange--correlation energy.
GBRV ultrasoft pseudopotentials~\cite{Garrity2014} were used to generate training data for the CE models and to calculate the force constants for the lattice thermal conductivity by the finite-displacement method~\cite{ParlinskiKawazoe,Togo2015,Togo2023}.
The kinetic energy cutoffs were set to 60 and 480~Ry for the wave functions and charge density, respectively.

To calculate the electron relaxation time of C15 using EPW, the
phonon frequencies and
electron--phonon matrix elements were obtained using
DFPT~\cite{Baroni2001} with norm-conserving pseudopotentials
(NCPP)~\cite{Hamann2013} from the PseudoDojo
library~\cite{vanSetten2018}.
This choice was required because the
EPW implementation used here supports only norm-conserving
pseudopotentials~\cite{Lee2023}. The matrix elements were then
interpolated using EPW to calculate the electron relaxation times.
The details of the computations are shown in 
Sec.~\ref{sec:epw}.
The same pseudopotentials were used to calculate the Bloch
wave functions from which the Wannier functions were constructed
for the electronic thermal-conductivity calculations using \textsc{BoltzWann}~\cite{Pizzi2014}.
The valence electrons treated
explicitly were $3s^23p^64s^2$ for Ca, $3s^23p^1$ for Al, and
$2s^22p^63s^2$ for Mg. The kinetic energy cutoffs were set to
80 and 320~Ry for the wave functions and charge density,
respectively.

We note that the crystal structures were fully optimized with both the GBRV ultrasoft pseudopotentials and the NCPP.
The optimized lattice parameters are listed in Table~\ref{tab:struct}.
They agree with each other to within 0.1\%.
Further computational details, including the $\mathbf{k}$-point grids, smearing, and convergence criteria, are given in the Supplemental Material.
\subsection{Crystal structures and cluster expansion}
\label{sec:crys}
In the AB$_2$ Laves phases of Mg--Al--Ca alloys, the A sites
are occupied by Ca, whereas the B sublattice is occupied by
Al and Mg in varying proportions. The C15, C36, and C14
structures are three polytypes of the AB$_2$ Laves phases,
distinguished by the stacking sequences of their quadruple-layer
units: ABC, ABAC, and AB, respectively.

For all three parent lattices, the arrangements of Al and Mg
on the B sites were explored over the full composition range
using CE models~\cite{Sanchez1984,Connolly1983}.
The CE  models were constructed using the Python library
\textsc{icet}~\cite{Angqvist2019}, and the symmetry-inequivalent
configurations were generated using its implementation of the
Hart--Forcade algorithm~\cite{hart2008algorithm,hart2009generating}.
The results of the CE calculations are presented in Sec.~\ref{sec:CEresults} and the Supplemental Material.
The crystal structures used for the thermal-transport calculations were selected on the basis of the CE predictions and their formation energies were evaluated.
Based on this comparison, stoichiometric $\mathrm{CaAl_2}$ was
selected as the C15 model, consistent with the experimentally
reported narrow homogeneity range of this phase~\cite{Amerioun2003}.
For C36, we selected the lowest-energy ordered configuration
predicted by the CE within the C36 parent lattice, at $x=0.375$,
corresponding to $\mathrm{CaAl_{1.25}Mg_{0.75}}$.
This composition lies within the experimentally reported C36
composition range~\cite{Amerioun2003}.

\begin{figure}[tb]
\centering
\includegraphics[width=85mm]{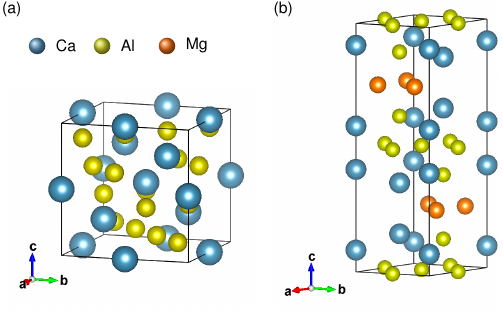}
\caption{(Color online) Crystal structures of (a) C15 CaAl$_2$
(conventional cubic cell) and (b) C36 CaAl$_{1.25}$Mg$_{0.75}$
(unit cell) used in the calculations.
The structures were drawn with VESTA~\cite{Momma2011}.}
\label{fig:struct}
\end{figure}

Neutron-diffraction measurements indicated partial site occupancies
of Al and Mg on the B sublattice of the experimental C36 phase~\cite{Amerioun2003}.
Because the experimental partial site occupancies cannot
be represented directly by a single atomic configuration,
we used a fully ordered 24-atom model and selected the
arrangement of Al and Mg on the B sites with the lowest
energy predicted by the CE calculations.
The crystal structures are shown in Fig.~\ref{fig:struct}, and the space groups and Wyckoff positions are listed in Table~\ref{tab:struct}.

\subsection{Electronic thermal conductivity using Wannier interpolation}
\label{sec:kappae}
\begin{figure}[tb]
\centering
\includegraphics[width=85mm]{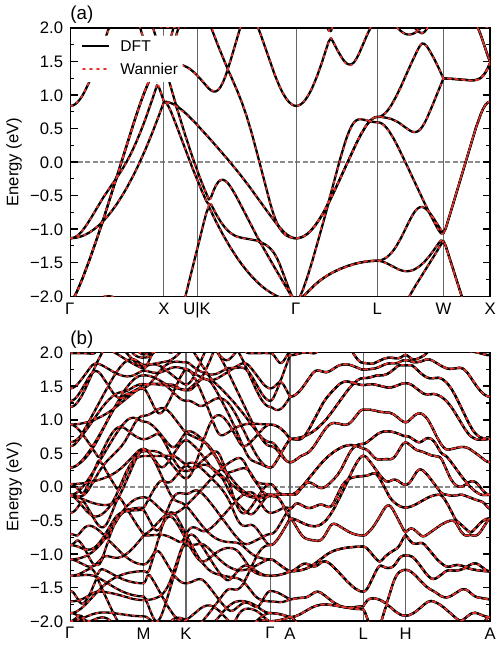}
\caption{(Color online) Electronic band structures of (a) C15 CaAl$_2$ and
(b) C36 CaAl$_{1.25}$Mg$_{0.75}$.
Black solid and red dotted curves show the DFT and Wannier-interpolated
band structures, respectively. The energies are measured from the Fermi level.}
\label{fig:wann}
\end{figure}

\begin{table}[tb]
\caption{Crystal structures and lattice parameters used in this work.
For the Laves polytypes, the stacking sequences of the
quadruple-layer units are ABC for C15 and ABAC for C36.
The corresponding stacking directions are [111] and [0001],
respectively.
The internal coordinates and lattice parameters in the
Norm-conserving (PseudoDojo) row were optimized using
norm-conserving PseudoDojo pseudopotentials.
The lattice parameters in the Ultrasoft (GBRV) row were optimized
using the ultrasoft GBRV pseudopotentials employed for the phonon
calculations (Sec.~\ref{sec:kappal}).}
\label{tab:struct}
\centering
\footnotesize
\setlength{\tabcolsep}{3.5pt}
\renewcommand{\arraystretch}{1.15}
\begin{tabular}{@{}lccc@{}}
\hline\hline
 & C15 & \multicolumn{2}{c}{C36} \\
\hline
Composition       & CaAl$_2$        & \multicolumn{2}{c}{CaAl$_{1.25}$Mg$_{0.75}$} \\
Space group       & $Fd\bar{3}m$    & \multicolumn{2}{c}{$P6_3/mmc$} \\
Stacking sequence & ABC             & \multicolumn{2}{c}{ABAC} \\
Number of atoms   & 6$^{a)}$        & \multicolumn{2}{c}{24} \\
\hline
\multicolumn{4}{@{}l}{Wyckoff positions} \\
\quad Ca & $8a$  & \multicolumn{2}{c}{$4e$ ($z=0.0875$)} \\
         &       & \multicolumn{2}{c}{$4f$ ($z=0.8527$)} \\
\quad Al & $16d$ & \multicolumn{2}{c}{$4f$ ($z=0.1209$)} \\
         &       & \multicolumn{2}{c}{$6g$} \\
\quad Mg & ---   & \multicolumn{2}{c}{$6h$ ($x=0.1661$)} \\
\hline
Lattice constant (\AA) & $a$ & $a$ & $c$ \\
\quad Norm-conserving (PseudoDojo) & 7.938 & 5.799 & 18.960 \\
\quad Ultrasoft (GBRV)             & 7.935 & 5.801 & 18.964 \\
\quad Experiment                   & 8.022$^{b)}$ & 5.835$^{c)}$ & 18.897$^{c)}$ \\
\hline\hline
\end{tabular}
\par\smallskip
{\raggedright\footnotesize
$^{a)}$ The primitive cell of C15 contains six atoms, whereas
the Wyckoff multiplicities refer to the conventional cubic cell
containing 24 atoms.\\
$^{b)}$ CaAl$_2$, Ref.~\citen{Pearson1958}, as quoted in Ref.~\citen{Suzuki2004}.\\
$^{c)}$ CaAl$_{1.34}$Mg$_{0.66}$, Ref.~\citen{Amerioun2003}.
\par}
\end{table}

The electronic transport coefficients were calculated from the electron BTE within the relaxation time approximation.
By solving the BTE, the electrical conductivity tensor $\boldsymbol{\sigma}$ and the thermal conductivity tensor at zero electric field, $\mathbf{K}$, can be written as integrals of a single function, the TDF $\Sigma^{\alpha\beta}(\varepsilon)$:
\begin{equation}
\sigma^{\alpha\beta}
=
e^2
\int d\varepsilon\,
\left(-\frac{\partial f}{\partial\varepsilon}\right)
\Sigma^{\alpha\beta}(\varepsilon),
\label{eq:sigma}
\end{equation}
\begin{equation}
K^{\alpha\beta}
=
\frac{1}{T}
\int d\varepsilon\,
(\varepsilon-\mu)^2
\left(-\frac{\partial f}{\partial\varepsilon}\right)
\Sigma^{\alpha\beta}(\varepsilon),
\label{eq:K}
\end{equation}
where $f$ is the Fermi--Dirac distribution function, $\mu$ is the chemical potential, and $T$ is the temperature.
The TDF is defined as
\begin{equation}
\Sigma^{\alpha\beta}(\varepsilon)
=
\frac{2}{N_{\mathbf{k}}V}
\sum_{n\mathbf{k}}
v_{n\mathbf{k}}^{\alpha}
v_{n\mathbf{k}}^{\beta}
\tau_{n\mathbf{k}}
\delta(\varepsilon-\varepsilon_{n\mathbf{k}}),
\label{eq:TDF}
\end{equation}
where $N_{\mathbf{k}}$ is the number of $\mathbf{k}$ points sampled in the Brillouin zone, $V$ is the unit-cell volume, and $\varepsilon_{n\mathbf{k}}$, $v_{n\mathbf{k}}^{\alpha}$, and $\tau_{n\mathbf{k}}$ are the energy, the $\alpha$ component of the group velocity, and the relaxation time of the electronic state $n\mathbf{k}$, respectively.
The factor of 2 accounts for the spin degeneracy.
The TDF depends on the group velocities, the relaxation times, and the density of states (DOS).

Under zero electric current, the electronic thermal conductivity is $\boldsymbol{\kappa}_\mathrm{e} = \mathbf{K} -
T\mathbf{S}\boldsymbol{\sigma}\mathbf{S}$, where $\mathbf{S}$ is the Seebeck coefficient tensor.
In the present systems, the second term was about 0.1\% of $\mathbf{K}$ or less.
We therefore approximated $\boldsymbol{\kappa}_\mathrm{e}$ by $\mathbf{K}$.

The band energies and group velocities on fine $\mathbf{k}$-point grids were obtained by Wannier interpolation.
Maximally localized Wannier functions~\cite{Marzari1997,Souza2001} were constructed with Wannier90~\cite{Pizzi2020}, with the initial projections generated by the selected columns of the density matrix (SCDM) method~\cite{Damle2018}.
The interpolated band structures agree well with the DFT band structures
(Fig.~\ref{fig:wann}).
The transport coefficients were calculated at 300~K with the BoltzWann module~\cite{Pizzi2014} on $120\times120\times120$ (C15) and
$100\times100\times31$ (C36) $\mathbf{k}$-point grids.
The values of $\kappa_\mathrm{e}$ on these grids differed from those on the next coarser grids by 1.0~W\,m$^{-1}$\,K$^{-1}$ or less (Table~S2).
The chemical potential $\mu$ was set to the Fermi level $E_\mathrm{F}$ obtained from the self-consistent DFT calculations.
To examine the dependence on the position of $E_\mathrm{F}$, $\kappa_\mathrm{e}$ was also calculated as a function of $\mu$ within $\pm 0.4$~eV of $E_\mathrm{F}$.

We took the relaxation time as a constant, $\tau_{n\mathbf{k}} = \tau$, which is known as the constant relaxation time approximation (CRTA).
For C15, $\tau$ was set to the average relaxation time $\langle\tau\rangle = 11.98$~fs obtained from the electron--phonon calculations described in Sec.~\ref{sec:epw}.
For C36, the electron--phonon calculation was not performed because of the computational cost for the 24-atom unit cell, and $\tau = 10$~fs was adopted.
This value is the same as the average relaxation time of the C14 Laves phase MgZn$_2$ (10.0~fs)~\cite{Wang2023}.

Following Wang \textit{et al.}~\cite{Wang2023}, we define the
electronic heat-capacity contribution of each state $n\mathbf{k}$ as
\begin{equation}
c_{n\mathbf{k}}
=
\frac{1}{V}
\frac{(\varepsilon_{n\mathbf{k}}-\mu)^{2}}{T}
\left(-\frac{\partial f}{\partial\varepsilon}\right)_{\varepsilon=\varepsilon_{n\mathbf{k}}}.
\label{eq:cnk}
\end{equation}
The volumetric electronic heat capacity is obtained by taking the temperature derivative of the electronic energy density~\cite{Ashcroft1976}.
It can be written in terms of $c_{n\mathbf{k}}$ as
\begin{equation}
C_{\mathrm{e}} = \frac{2}{N_{\mathbf{k}}}\sum_{n\mathbf{k}} c_{n\mathbf{k}}.
\label{eq:Ce}
\end{equation}
Wang \textit{et al.}~\cite{Wang2023} used both
$c_{n\mathbf{k}}$ and $\tau_{n\mathbf{k}}$ as weights in averaging
the electron group velocity. Here, we define the mean-square
electron group velocity using $c_{n\mathbf{k}}$ alone as the
weight:
\begin{equation}
\langle(v^{\alpha})^{2}\rangle
=
\frac{\displaystyle\sum_{n\mathbf{k}}c_{n\mathbf{k}}(v_{n\mathbf{k}}^{\alpha})^{2}}
{\displaystyle\sum_{n\mathbf{k}}c_{n\mathbf{k}}}.
\label{eq:v2e}
\end{equation}
This definition separates the band-structure contribution from
the relaxation time.
Within the CRTA, $K^{\alpha\alpha}$ can be rewritten as
\begin{equation}
\kappa_{\mathrm{e}}^{\alpha\alpha}
\simeq K^{\alpha\alpha}
= \frac{2}{N_{\mathbf{k}}}\sum_{n\mathbf{k}} c_{n\mathbf{k}}(v_{n\mathbf{k}}^{\alpha})^{2}\tau
= C_{\mathrm{e}}\langle(v^{\alpha})^{2}\rangle\tau.
\label{eq:decomp}
\end{equation}
This relation allows the difference in electronic thermal conductivity between C15 and C36 to be analyzed in terms of
$C_{\mathrm{e}}$, $\langle(v^{\alpha})^{2}\rangle$, and $\tau$.
Hereafter, the right-hand side of Eq.~(\ref{eq:decomp}) is denoted by $\kappa_{\mathrm e}^{\mathrm{kin}}$.
The quantities $C_{\mathrm{e}}$ and $\langle(v^{\alpha})^{2}\rangle$ were evaluated at 300~K on the same $\mathbf{k}$-point grids as the transport coefficients.
For cubic C15, the three diagonal components are equivalent. 
For hexagonal C36, the in-plane and out-of-plane components are referred to as the $a$- and $c$-axis components, respectively.

\subsection{Electron--phonon scattering and relaxation time in C15}\label{sec:epw}
In intermetallic compounds near room temperature, electron scattering mainly arises from the electron--phonon interaction~\cite{Wang2023}.
We therefore considered only electron--phonon scattering.
The relaxation time $\tau_{n\mathbf{k}}$ due to the electron--phonon interaction is given by~\cite{Lee2023}
\begin{equation}
\begin{split}
\frac{1}{\tau_{n\mathbf{k}}}
={}&
\frac{2\pi}{\hbar}
\sum_{m\nu}
\int_{\mathrm{BZ}}
\frac{d\mathbf{q}}{\Omega_{\mathrm{BZ}}}
\left|g_{mn\nu}(\mathbf{k},\mathbf{q})\right|^{2}
\\
&\times
\Bigl[
\left(n_{\mathbf{q}\nu}+1-f_{m\mathbf{k}+\mathbf{q}}\right)
\delta\!\left(\varepsilon_{n\mathbf{k}}-\varepsilon_{m\mathbf{k}+\mathbf{q}}
-\hbar\omega_{\mathbf{q}\nu}\right)
\\
&\quad+
\left(n_{\mathbf{q}\nu}+f_{m\mathbf{k}+\mathbf{q}}\right)
\delta\!\left(\varepsilon_{n\mathbf{k}}-\varepsilon_{m\mathbf{k}+\mathbf{q}}
+\hbar\omega_{\mathbf{q}\nu}\right)
\Bigr],
\end{split}
\label{eq:invtau}
\end{equation}
where $g_{mn\nu}(\mathbf{k},\mathbf{q})$ is the electron--phonon matrix element describing the scattering from the state $n\mathbf{k}$ to the state $m\mathbf{k}+\mathbf{q}$ via the phonon of branch $\nu$ and wave vector $\mathbf{q}$, $\omega_{\mathbf{q}\nu}$ is the phonon frequency,
$n_{\mathbf{q}\nu}$ is the Bose--Einstein distribution function, and $\Omega_{\mathrm{BZ}}$ is the volume of the Brillouin zone.
Equation~(\ref{eq:invtau}) can also be written as
$1/\tau_{n\mathbf{k}}
=2|\mathrm{Im}\,\Sigma^{R}_{n\mathbf{k}}|/\hbar$,
where $\Sigma^{R}_{n\mathbf{k}}$ is the retarded electron
self-energy due to the electron--phonon interaction, evaluated
at $\varepsilon_{n\mathbf{k}}$~\cite{Giustino2007,Noffsinger2010,Ponce2016}.

We used DFPT to calculate the phonon frequencies and eigenvectors, and the electron--phonon matrix elements, on coarse $6\times6\times6$ $\mathbf{k}$- and $\mathbf{q}$-point grids.
The electron--phonon matrix elements were then interpolated to uniform
$60\times60\times60$ $\mathbf{k}$-point and $30\times30\times30$
$\mathbf{q}$-point fine grids by Wannier interpolation~\cite{Giustino2007}, as implemented in the EPW code (version 6.0)~\cite{Noffsinger2010,Ponce2016,Lee2023}.
The maximally localized Wannier functions used here were constructed separately from those in Sec.~\ref{sec:kappae} (see the Supplemental Material).
The delta functions in Eq.~(\ref{eq:invtau}) were replaced by Gaussians of width 0.05~eV.
The temperature was set to 300~K.
The Fermi level was recalculated on the fine $\mathbf{k}$-point grid.

The relaxation time used in the CRTA (Sec.~\ref{sec:kappae}) was
determined as a weighted average of $\tau_{n\mathbf{k}}$~\cite{Wang2023}:
\begin{equation}
\langle\tau\rangle
=
\frac{
\displaystyle
\sum_{n\mathbf{k}}
(\varepsilon_{n\mathbf{k}}-\mu)^{2}
\left(-\frac{\partial f}{\partial\varepsilon}\right)_{\varepsilon=\varepsilon_{n\mathbf{k}}}
\tau_{n\mathbf{k}}
}{
\displaystyle
\sum_{n\mathbf{k}}
(\varepsilon_{n\mathbf{k}}-\mu)^{2}
\left(-\frac{\partial f}{\partial\varepsilon}\right)_{\varepsilon=\varepsilon_{n\mathbf{k}}}
},
\label{eq:tauavg}
\end{equation}
where $\mu$ is the Fermi level on the fine $\mathbf{k}$-point grid.
The weight in Eq.~(\ref{eq:tauavg}) is the same factor as in
Eq.~(\ref{eq:K}).
The convergence of $\langle\tau\rangle$ with respect to the
fine $\mathbf{k}$- and $\mathbf{q}$-point meshes is summarized
in Table~S3.

\subsection{Phonon calculations and lattice thermal conductivity}\label{sec:kappal}
The lattice thermal conductivity was calculated by solving the phonon BTE within the relaxation time approximation, as implemented in phono3py~\cite{Togo2015,Togo2023}.
In this approximation, the lattice thermal conductivity tensor can be written as~\cite{Togo2015}
\begin{equation}
\boldsymbol{\kappa}_{\mathrm{l}}
=
\frac{1}{N_{\mathbf{q}}V}
\sum_{\mathbf{q}\nu}
C
_{\mathbf{q}\nu}
\mathbf{v}_{\mathbf{q}\nu}\otimes\mathbf{v}_{\mathbf{q}\nu}
\tau_{\mathbf{q}\nu},
\label{eq:kappal}
\end{equation}
where $\mathbf{q}$ and $\nu$ denote the phonon wave vector and branch, respectively, $N_{\mathbf{q}}$ is the number of $\mathbf{q}$ points,
$C_{\mathbf{q}\nu}$ is the mode heat capacity,
$\mathbf{v}_{\mathbf{q}\nu}$ is the phonon group velocity, and
$\tau_{\mathbf{q}\nu}$ is the phonon lifetime.
The phonon lifetime was obtained from the imaginary part of the phonon self-energy $\Gamma_{\mathbf{q}\nu}$ as
$\tau_{\mathbf{q}\nu} = 1/(2\Gamma_{\mathbf{q}\nu})$~\cite{Togo2015}.
We considered only three-phonon scattering.
Phonon--electron scattering and isotope scattering were not included.

Second- and third-order force constants were obtained by the supercell approach with finite atomic displacements of 0.06~bohr (0.032~\AA)~\cite{ParlinskiKawazoe, Togo2015}.
For both phases, $2\times2\times2$ supercells
containing 192 atoms were constructed from the
24-atom conventional cubic and hexagonal primitive
unit cells of the C15 and C36 phases, respectively.
For C36, displacement pairs separated by more than 10~bohr (5.29~\AA) were omitted in the calculation of the third-order force constants to reduce the number of supercell calculations.
The lattice thermal conductivity was calculated from 300 to 1000~K on $23\times23\times23$ (C15) and $23\times23\times7$ (C36) $\mathbf{q}$-point grids.
For both phases, the $\mathbf{q}$-point grids are defined with respect to the reciprocal lattice of the 24-atom unit cell, i.e., the conventional cell for C15.
The values of $\kappa_{\mathrm{l}}$ differed from those on
$20\times20\times20$ (C15) and $15\times15\times5$ (C36) grids by less than 1\% at all temperatures.
The values at 300~K are listed in Table~S4.
The tetrahedron method was used in the calculation of the imaginary parts of the self-energies~\cite{Togo2015}.

To characterize the phonon lifetimes relevant to lattice thermal transport, we defined an effective phonon lifetime as the average of $\tau_{\mathbf{q}\nu}$ weighted by $C_{\mathbf{q}\nu}|\mathbf{v}_{\mathbf{q}\nu}|^{2}$:
\begin{equation}
\tau_{\mathrm{eff}}
=
\frac{\displaystyle\sum_{\mathbf{q}\nu}C_{\mathbf{q}\nu}
\left|\mathbf{v}_{\mathbf{q}\nu}\right|^{2}\tau_{\mathbf{q}\nu}}
{\displaystyle\sum_{\mathbf{q}\nu}C_{\mathbf{q}\nu}
\left|\mathbf{v}_{\mathbf{q}\nu}\right|^{2}},
\label{eq:tau_eff}
\end{equation}
where the sums run over all $\mathbf{q}$ points on the grid and all branches.
This weighting corresponds to the heat-capacity and velocity
factors in the trace of Eq.~(\ref{eq:kappal}).
Consequently, $\tau_{\mathrm{eff}}$ emphasizes phonon modes that contribute strongly to heat transport rather than providing a simple arithmetic average over all phonon modes.
We also defined the volumetric heat capacity
$C_{V} = (N_{\mathbf{q}}V)^{-1}\sum_{\mathbf{q}\nu}C_{\mathbf{q}\nu}$
and the heat-capacity-weighted average of the squared group velocity
\begin{equation}
\langle|\mathbf{v}|^{2}\rangle_{C}
=
\frac{\displaystyle\sum_{\mathbf{q}\nu}C_{\mathbf{q}\nu}
\left|\mathbf{v}_{\mathbf{q}\nu}\right|^{2}}
{\displaystyle\sum_{\mathbf{q}\nu}C_{\mathbf{q}\nu}}.
\label{eq:v2C}
\end{equation}
When $|\mathbf{v}_{\mathbf{q}\nu}|^{2}$ in Eq.~(\ref{eq:v2C}) is replaced by
$(v_{\mathbf{q}\nu}^{\alpha})^{2}$, the $\alpha$ component
$\langle(v^{\alpha})^{2}\rangle_{C}$ is obtained.
The diagonal components of $\boldsymbol{\kappa}_{\mathrm{l}}$ in
Eq.~(\ref{eq:kappal}) can then be approximated as
\begin{equation}
\kappa_{\mathrm{l}}^{\alpha\alpha}
\simeq C_{V}\langle(v^{\alpha})^{2}\rangle_{C}\,\tau_{\mathrm{eff}}.
\label{eq:kl_decomp}
\end{equation}
This expression has the same form as Eq.~(\ref{eq:decomp}) for electronic thermal conductivity.
Hereafter, the right-hand side of Eq.~(\ref{eq:kl_decomp}) is
denoted by $\kappa_{\mathrm l}^{\mathrm{kin}}$.

\begin{figure}[tb]
\centering
\includegraphics[width=0.9\linewidth]{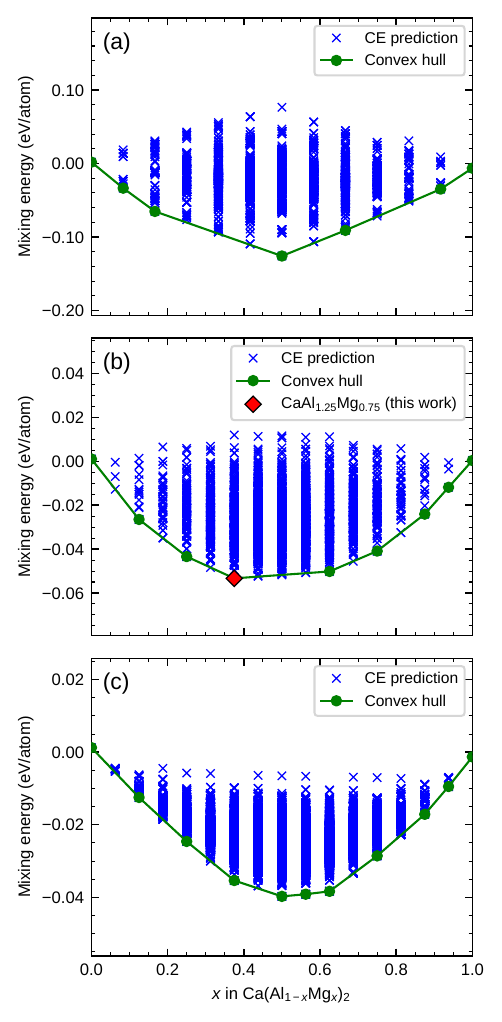}
\caption{(Color online) Mixing energies of (a) C15, (b) C36, and (c) C14 Laves phases of Ca(Al$_{1-x}$Mg$_{x}$)$_2$ alloys
as functions of the Mg fraction $x$ on the B sites.
The crosses show the energies predicted by the CE models for all symmetrically distinct
arrangements of Al and Mg in the cells containing 6 and 18 atoms for C15, 24 atoms for C36, and 12 and 24 atoms for C14,
and the solid lines show the convex hulls.
The red diamond in (b) marks the ordered
$\mathrm{CaAl_{1.25}Mg_{0.75}}$ configuration used for the
C36 transport calculations.
The mixing energies were calculated without structural relaxation and are measured from those of
CaAl$_2$ ($x = 0$) and CaMg$_2$ ($x = 1$) with the same structure.
Note that the vertical scales differ among the panels.}
\label{fig:hull}
\end{figure}
\section{Results and Discussion}
\subsection{Phase stability and atomic configurations}
\label{sec:CEresults}
The mixing energies of the three Laves
phases, C15, C36, and C14, in
Ca(Al$_{1-x}$Mg$_x$)$_2$ as a function of the Mg fraction $x$ on the B sublattice are shown in Fig.~\ref{fig:hull}.
As depicted in Fig.~S1 in the Supplemental Material, the CE models accurately reproduced the mixing
energies obtained from the DFT calculations.
The fitting accuracy of the CE models was evaluated
using the coefficient of determination ($R^2$) and
the root-mean-square error (RMSE).
The $R^2$ values were 0.998, 0.995, and 0.986
for the C15, C36, and C14 phases, respectively,
with corresponding RMSEs of 1.36, 0.840, and
0.507~meV/atom.

\begin{figure}[t]
  \centering
  \includegraphics[width=\columnwidth]
    {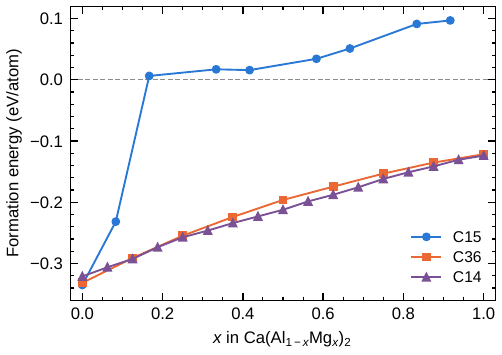}
  \caption{(Color online)
  Formation energies of the C15, C36, and C14 Laves phases as functions of
  the Mg fraction $x$ on the B sites in Ca(Al$_{1-x}$Mg$_{x}$)$_{2}$.
  At each composition, the lowest-energy atomic configuration predicted by
  the CE model was fully optimized by DFT, and its formation energy was
  evaluated with Eq.~(S1) in the Supplemental Material relative to fcc Ca, fcc Al, and hcp Mg.
  }
  \label{fig:formation_energy}
\end{figure}

The structures on the convex hulls shown in Fig.~\ref{fig:hull}
were fully relaxed using DFT calculations, and their formation
energies were evaluated relative to the elemental reference
states: hcp Mg, fcc Al, and fcc Ca.
The results in Fig.~\ref{fig:formation_energy} indicate that C15 is energetically favored over C14 and C36 only
near the stoichiometric composition $\mathrm{CaAl_2}$.
Based on these results, stoichiometric $\mathrm{CaAl_2}$ was selected as the C15 structure for the thermal-transport calculations. 

At higher Mg concentrations, the C14 and C36 structures become more
competitive in formation energy. 
Within the fixed C36 parent lattice, the lowest-energy configuration is found at $x=0.375$
[Fig.~\ref{fig:hull}(b)]. 
After full structural relaxation, the formation energy of C14 is slightly lower than that of C36 for $x\geq0.125$, and the difference is about 10~meV/atom at $x=0.375$ (Fig.~\ref{fig:formation_energy}).
Experimentally, however, the C36 phase is observed at this composition~\cite{Amerioun2003}.
For C36, the ordered configuration with the lowest energy predicted by the CE at
$x=0.375$, corresponding to $\mathrm{CaAl_{1.25}Mg_{0.75}}$, was adopted.
The selected ordered C36 structure has the space group $P6_3/mmc$ (No.~194).
Ca atoms occupy the $4e$ and $4f$ sites, Al atoms occupy the $4f$ and $6g$ sites, and Mg atoms occupy the $6h$ sites (see Table~\ref{tab:struct}).
Its composition, $\mathrm{CaAl_{1.25}Mg_{0.75}}$, is within the homogeneity range of the C36 phase reported experimentally~\cite{Amerioun2003}.
This ordered structure was used as a model of the C36 phase in the thermal-transport calculations.
A comparison with the free energy of mixing of the random solid solution suggests that the random solid solution of C36 becomes more stable than the ordered arrangements above about 700~K (Fig.~S1).

We next compare the optimized lattice parameters of the C15 and C36 structures with experimental values.
The lattice constant of C15 optimized using norm-conserving
PseudoDojo pseudopotentials is 7.938~\AA, compared with the
experimental value of 8.022~\AA~(Ref.~\citen{Pearson1958},
as quoted in Ref.~\citen{Suzuki2004}).
For C36, the optimized lattice constants are $a=5.799$~\AA{} and $c=18.960$~\AA, which agree well with the experimental values of $a=5.835$~\AA{} and $c=18.897$~\AA~\cite{Amerioun2003}.
As summarized in Table~\ref{tab:struct}, all calculated lattice constants agree with the experimental values to within 1.1\%. 

\subsection{Electronic thermal conductivity of C15 and C36}
\begin{figure}[tb]
  \centering
  \includegraphics[width=0.95\linewidth]{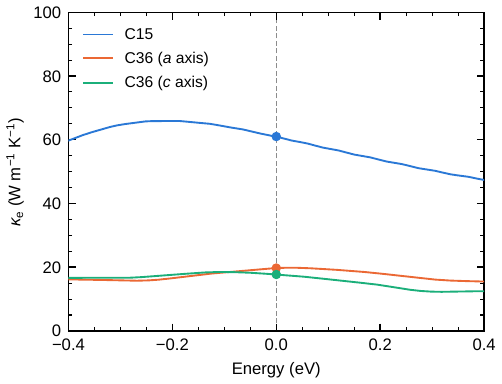}
  \caption{(Color online)
  Electronic thermal conductivity of C15 and C36 at 300~K as a function of the chemical potential $\mu$. The energy on the horizontal axis is $\mu$ measured from $E_{\mathrm{F}}$. The symbols indicate the values at $\mu=E_{\mathrm{F}}$. For C36, the $a$- and $c$-axis components are shown separately.
  }
  \label{fig:kappae_mu}
\end{figure}

The electronic thermal conductivity at 300~K is shown in Fig.~\ref{fig:kappae_mu} as a function of the chemical potential. At $\mu=E_{\mathrm{F}}$, $\kappa_{\mathrm{e}}$ is 61.0~W\,m$^{-1}$\,K$^{-1}$ for C15 and 19.7 and 17.7~W\,m$^{-1}$\,K$^{-1}$ along the $a$ and $c$ axes of C36, respectively (Table~\ref{tab:kappa_e}).
Using the relaxation times specified above, the electronic thermal conductivity of C15 is approximately 3.1 and 3.4 times the $a$- and $c$-axis values of C36, respectively. The anisotropy of C36 is relatively small. Within $\pm0.1$~eV of $E_{\mathrm F}$, $\kappa_{\mathrm e}$ of each phase changes by less than 9\%. 
With the adopted relaxation times, the ratio of $\kappa_{\mathrm e}$ between C15 and C36 remains between 3.0 and 3.5 in this range.

\begin{table}[tbp]
  \caption{Electronic thermal conductivity of the C15 and C36
phases at 300~K. 
The product
$C_{\mathrm{e}}\langle(v^\alpha)^2\rangle\tau$,
denoted by $\kappa_{\mathrm{e}}^{\mathrm{kin}}$, is compared with the electronic thermal conductivity $\kappa_{\mathrm{e}}^{\mathrm{BW}}$ calculated using BoltzWann, where $\alpha$ denotes the crystallographic direction. For the C36 phase, a relaxation time of 10~fs is assumed in both evaluations.}
  \label{tab:kappa_e}
\centering
\footnotesize
\setlength{\tabcolsep}{3pt}
\begin{tabular}{lccccc}
    \hline\hline
& $C_\mathrm{e}$
& $\langle (v^{\alpha})^2 \rangle$
& $\tau$
& $\kappa_{\mathrm{e}}^{\mathrm{kin}}$
& $\kappa_{\mathrm{e}}^{\mathrm{BW}}$ \\
     & $10^{4}\,\mathrm{J\,m^{-3}\,K^{-1}}$
     & $10^{10}\,\mathrm{m^{2}\,s^{-2}}$
     & fs
     & $\mathrm{W\,m^{-1}\,K^{-1}}$ 
     & $\mathrm{W\,m^{-1}\,K^{-1}}$ \\
    \hline
    C15              & 2.59 & 19.70 & 11.98 & 61.0 & 61.0 \\
    C36 ($a$)   & \multirow{2}{*}{2.98} & 6.614 & \multirow{2}{*}{10} & 19.7 & 19.7 \\
    C36 ($c$)   & & 5.936 &     & 17.7 & 17.7 \\
    \hline\hline
  \end{tabular}
\end{table}


To clarify why C15 has a higher electronic thermal conductivity than C36 at 300~K, we compare the three factors in Eq.~(\ref{eq:decomp}).
As shown in Table~\ref{tab:kappa_e}, the product of these factors agrees with the electronic thermal conductivity calculated using BoltzWann to within 0.1\%.
The volumetric electronic heat capacity $C_{\mathrm e}$ of C15 is 0.87 times that of C36.
The heat-capacity-weighted average of the squared group velocity, $\langle(v^\alpha)^2\rangle$, is 2.98 and 3.32 times as large in C15 as along the $a$ and $c$ axes of C36, respectively.
The electron relaxation time used in the transport calculations is 11.98~fs for C15 and 10~fs for C36, with the latter taken as an assumed constant. Thus, the larger squared group velocity is the main contributor to the higher electronic thermal conductivity of C15.

To compare the contributions of the electronic states independently of the relaxation time, we consider $C_{\mathrm e}\langle(v^\alpha)^2\rangle$, which corresponds to $\kappa_{\mathrm e}^{\alpha\alpha}/\tau$ within the CRTA.
The value for C15 is 2.59 and 2.88 times those for the $a$ and
$c$ axes of C36, respectively.
Thus, the electronic structure of C15 provides a larger electronic thermal transport coefficient per relaxation time, mainly because of its larger group velocity.

\begin{figure}[tb]
  \centering
  \includegraphics[width=0.95\linewidth]{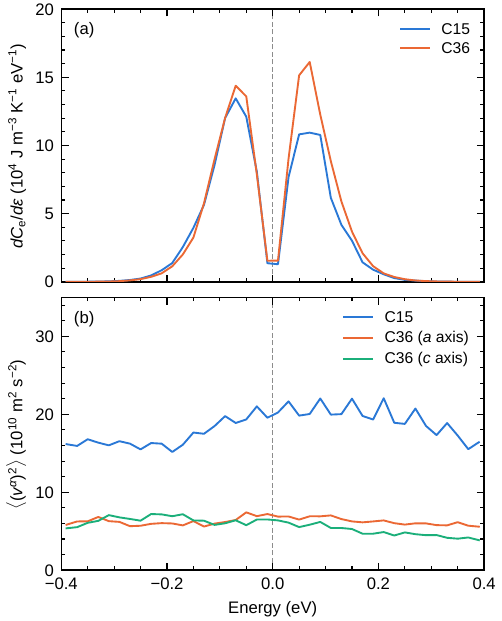}
  \caption{(Color online)
  (a) Energy-resolved electronic heat capacity $dC_{\mathrm{e}}/d\varepsilon$ and
  (b) heat-capacity-weighted average of the squared electronic group velocity, $\langle(v^{\alpha})^{2}\rangle$, of C15 and C36 at 300~K.
  Both quantities were evaluated in each energy bin of 0.02~eV.
  The energy is measured from $E_{\mathrm{F}}$.}
  \label{fig:v2e}
\end{figure}

The energy-resolved electronic heat capacity
$dC_{\mathrm e}/d\varepsilon$ and
$\langle(v^{\alpha})^{2}\rangle$ are shown in
Fig.~\ref{fig:v2e}.
The two peaks in $dC_{\mathrm e}/d\varepsilon$ arise from the
thermal weighting factor in Eq.~(\ref{eq:cnk}).
The factor $(\varepsilon-\mu)^2$ suppresses the contribution at
$\varepsilon=\mu$, while $-\partial f/\partial\varepsilon$
suppresses contributions far from $\mu$.
For a constant electronic DOS, their product
peaks at $\varepsilon-\mu \simeq \pm 2.4 k_{\mathrm B}T$,
or approximately $\pm 0.062$~eV at 300~K.
The energy dependence of the DOS gives rise to
the asymmetry between the two peaks and the differences
between C15 and C36.
For both phases, states within $\pm 0.2$~eV of $E_{\mathrm F}$
account for 98\% of $C_{\mathrm e}$. Within this energy window,
C15 has a larger $\langle(v^\alpha)^2\rangle$ than C36 along either the $a$ or $c$ axis.

\begin{figure}[tb]
  \centering
\includegraphics[width=0.95\linewidth]{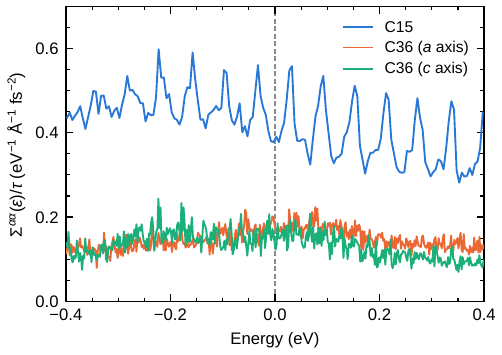}
  \caption{(Color online)
  Transport distribution function divided by the relaxation time,
  $\Sigma^{\alpha\alpha}(\varepsilon)/\tau$, for C15 and C36.
  For C36, the $a$- and $c$-axis components are shown separately.
  The energy is measured from $E_{\mathrm{F}}$.
  }
  \label{fig:tdf}
\end{figure}

Figure~\ref{fig:tdf} shows the transport distribution function
divided by the relaxation time. C15 has a larger
$\Sigma^{\alpha\alpha}(\varepsilon)/\tau$ than C36 over much of
the energy window that contributes to heat transport at 300~K.
Integrating these spectra with the thermal weight in
Eq.~(\ref{eq:K}) gives $K^{\alpha\alpha}/\tau$, which is close to
$\kappa_{\mathrm e}^{\alpha\alpha}/\tau$ because the thermoelectric
correction is negligibly small. By Eq.~(\ref{eq:decomp}), this quantity is equal to $C_{\mathrm e}\langle(v^\alpha)^2\rangle$ discussed above.

\subsection{Electron relaxation time in C15}
\label{sec:res_tau}

\begin{figure}[tb]
\centering
\includegraphics[width=0.95\linewidth]{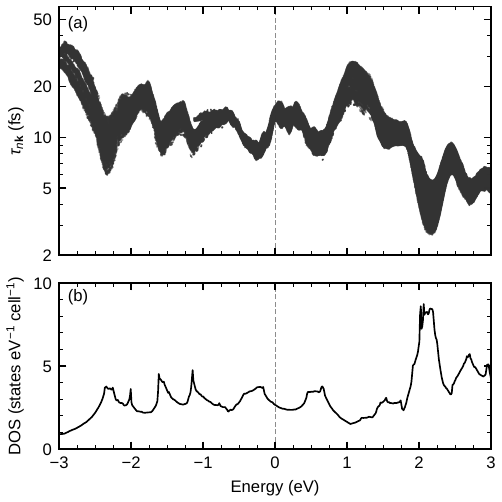}
\caption{
(a) Energy dependence of the electron relaxation times
$\tau_{n\mathbf{k}}$ of C15 at 300~K and
(b) the density of states (DOS).
The relaxation times in panel (a) were calculated using a
$60\times60\times60$ $\mathbf{k}$-point grid.
The energy is measured from $E_{\mathrm{F}}$, and the DOS is plotted per primitive cell.
}
\label{fig:tau}
\end{figure}

We next examine the electron relaxation time of C15.
The relaxation times $\tau_{n\mathbf{k}}$ at 300~K and the DOS are
shown in Fig.~\ref{fig:tau} as functions of the electron energy.
The relaxation time varies strongly with energy.
In Eq.~(\ref{eq:tauavg}), the states within $\pm 0.2$~eV of
$E_{\mathrm{F}}$ account for 98\% of the weight.
The average relaxation time is
$\langle\tau\rangle = 11.98$~fs.

The relaxation time tends to be shorter in energy ranges with
a larger DOS. This behavior is consistent with the increased
phase space for scattering, although the electron--phonon matrix
elements also contribute to the scattering rate~\cite{Ponce2016,Liang2017}.
At 300~K, the average relaxation time of the C15 phase lies between the values of 10.0~fs for MgZn$_2$ and 19.1~fs for hcp Mg reported by Wang \textit{et al.}~\cite{Wang2023}, and is about 20\% longer than the 10~fs assumed for the C36 phase (Sec.~\ref{sec:kappae}).
For the C15 phase, $\langle\tau\rangle$ decreases approximately
as $1/T$ between 300 and 900~K (Fig.~S2).

\subsection{Lattice thermal conductivity and phonon transport mechanisms}

\begin{figure*}[tb]
  \centering
  \includegraphics[width=0.95\linewidth]{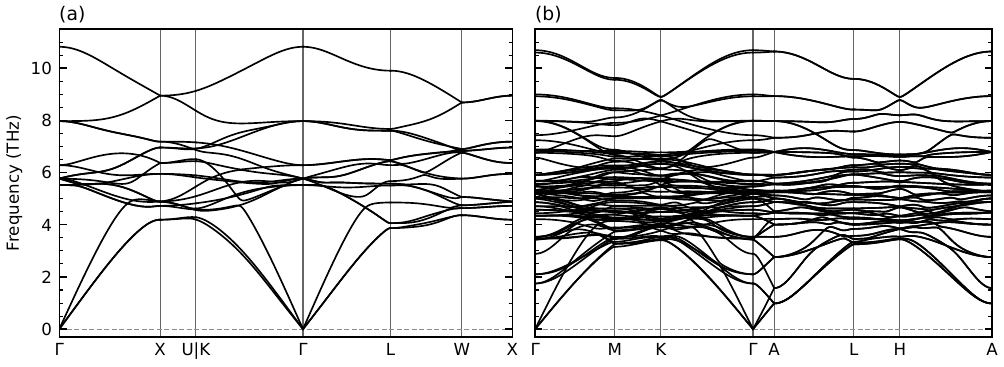}
  \caption{
  Phonon dispersions of (a) C15 CaAl$_2$ and
(b) C36 CaAl$_{1.25}$Mg$_{0.75}$, calculated with phonopy~\cite{Togo2023} using the second-order force constants obtained with phono3py.}
  \label{fig:phononbands}
\end{figure*}

\begin{figure*}[tb]
  \centering
  \includegraphics[width=\linewidth]{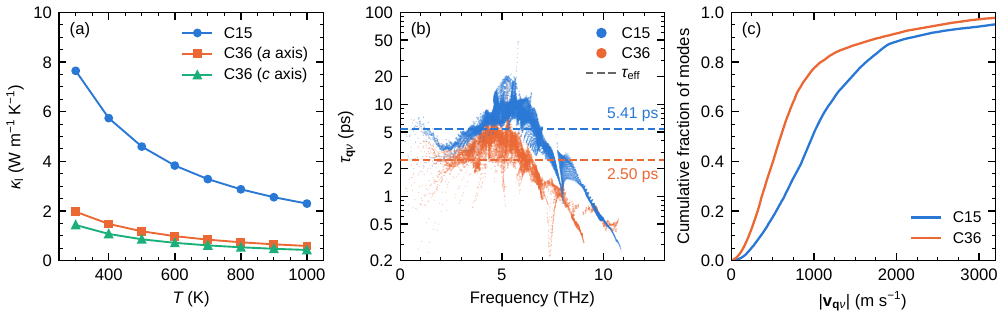}
  \caption{(Color online)
  (a) Temperature dependence of the lattice thermal conductivity of C15
  and the $a$- and $c$-axis components of C36.
  (b) Mode-resolved phonon lifetimes as functions of frequency for C15 and
  C36 at 300~K. The dashed lines indicate the effective phonon lifetimes defined by Eq.~(\ref{eq:tau_eff}).
  (c) Cumulative distributions of the magnitudes of the phonon group
  velocities for all phonon modes on the $\mathbf{q}$-point grid.}
  \label{fig:latticetc}
  \label{fig:phononlife}
\end{figure*}

The phonon dispersions of C15 and C36 are shown in
Fig.~\ref{fig:phononbands}. No imaginary-frequency modes appear,
confirming the dynamical stability of both optimized structures.
The phonon spectra of C15 and C36 span similar frequency ranges.
This similarity may partly reflect the quadruple-layer units shared by the C15 and C36 polytypes of the Laves phase.
These units are stacked along $[111]$ in C15 and along $[0001]$ in C36 (Table~\ref{tab:struct})~\cite{Suzuki2004,Suzuki2005}.

Figure~\ref{fig:latticetc}(a) shows the temperature dependence of the lattice thermal conductivity. At 300~K, $\kappa_{\mathrm{l}}$ is
7.64~W\,m$^{-1}$\,K$^{-1}$ for C15, whereas the $a$- and $c$-axis
components of C36 are 1.97 and 1.44~W\,m$^{-1}$\,K$^{-1}$,
respectively. 
The lattice thermal conductivity decreases with increasing
temperature in both phases. C15 retains a higher
$\kappa_{\mathrm l}$ than either component of C36 throughout
the calculated temperature range of 300--1000~K.

To identify which factors contribute to the higher lattice thermal
conductivity of C15 at 300~K, we compare the three factors in
Eq.~(\ref{eq:kl_decomp}) between C15 and C36. 
As shown in Table~\ref{tab:lattice}, the product of these factors
agrees with the lattice thermal conductivity calculated using phono3py to within 2.1\%.
The volumetric phonon
heat capacity $C_V$ of C15 is about 9\% larger than that of C36.
The effective phonon lifetime $\tau_{\mathrm{eff}}$ is 5.41~ps in C15 and 2.50~ps in C36, a factor of about 2.2.
The heat-capacity-weighted average of the squared phonon group velocity,
$\langle(v^\alpha)^2\rangle_C$, is 1.63 and 2.30 times as large
in C15 as along the $a$ and $c$ axes of C36, respectively.
Both the longer effective lifetime and the larger group
velocities contribute to the lattice thermal conductivity
of C15. When $|\mathbf{v}_{\mathbf{q}\nu}|^{2}$ in Eq.~(\ref{eq:tau_eff}) is replaced by $(v^{\alpha}_{\mathbf{q}\nu})^{2}$, the effective lifetimes of C36 are 2.48 and 2.55~ps for the $a$- and $c$-axis components, respectively. Thus, the difference between the $a$- and $c$-axis conductivities of C36 arises from the directional dependence of $\langle(v^\alpha)^2\rangle_C$ rather than from that of the phonon lifetimes.
The ratio of $\tau_{\mathrm{eff}}$ between C15 and C36 remains about 2.2 from 300 to 900~K (see Fig.~S3 in the Supplemental Material).

\begin{table}[tbp]
  \caption{Lattice thermal conductivities of the C15 and C36 phases at 300~K.
  The product
$C_V\langle(v^\alpha)^2\rangle_C\tau_{\mathrm{eff}}$,
where $\tau_{\mathrm{eff}}$ is the effective phonon lifetime defined by Eq.~(\ref{eq:tau_eff}), is denoted by
$\kappa_{\mathrm l}^{\mathrm{kin}}$ and compared with
$\kappa_{\mathrm l}^{\mathrm{ph3}}$ calculated using phono3py.
}
\label{tab:lattice}
\centering
\footnotesize
\setlength{\tabcolsep}{3pt}
\begin{tabular}{lccccc}
    \hline\hline
     & $C_V$
     & $\langle (v^{\alpha})^2 \rangle_C$
     & $\tau_\mathrm{eff}$
     & $\kappa_\mathrm{l}^{\mathrm{kin}}$
     & $\kappa_{\mathrm{l}}^{\mathrm{ph3}}$\\
     & $10^{6}\,\mathrm{J\,m^{-3}\,K^{-1}}$
     & $10^{6}\,\mathrm{m^{2}\,s^{-2}}$
     & ps
     & $\mathrm{W\,m^{-1}\,K^{-1}}$ & $\mathrm{W\,m^{-1}\,K^{-1}}$ \\
    \hline
    C15  & 1.84 & 0.768 & 5.41 & 7.64 & 7.64 \\
    C36 ($a$) & \multirow{2}{*}{1.69} & 0.472 & \multirow{2}{*}{2.50} & 1.98 & 1.97 \\
    C36 ($c$) & & 0.334 &      & 1.41 & 1.44 \\
    \hline\hline
  \end{tabular}
\end{table}
The mode-resolved phonon lifetimes and the cumulative distributions
of the group-velocity magnitudes are shown in Figs.~\ref{fig:phononlife}(b) and \ref{fig:phononlife}(c).
As shown in Fig.~\ref{fig:phononlife}(c), 78\% of the phonon modes in C36 have group velocities below 1000~m\,s$^{-1}$, whereas the corresponding fraction in C15 is 51\%.
This unweighted velocity distribution is consistent with the
larger heat-capacity-weighted group velocity of C15 shown in
Table~\ref{tab:lattice}. Together with the longer effective
lifetime, this explains its larger $\kappa_{\mathrm l}$.

\subsection{Total thermal conductivity and implications for Mg--Al--Ca alloys}
\begin{table}[tbp]
  \caption{Total thermal conductivity of C15 and C36 at 300~K.
For C36, the electronic contribution was evaluated assuming an
electron relaxation time of 10~fs.}
  \label{tab:total}
  \centering 
  \footnotesize
  \begin{tabular}{lcccc}
    \hline\hline
     & $\kappa_\mathrm{e}$ & $\kappa_\mathrm{l}$ & $\kappa$ & $\kappa_\mathrm{e}/\kappa$ \\
     & \multicolumn{3}{c}{$\mathrm{W\,m^{-1}\,K^{-1}}$} & \% \\
    \hline
    C15            & 61.0 & 7.64 & 68.6 & 88.9 \\
    C36 ($a$) & 19.7 & 1.97 & 21.7 & 90.9 \\
    C36 ($c$) & 17.7 & 1.44 & 19.1 & 92.5 \\
    \hline\hline
  \end{tabular}
\end{table}
The total thermal conductivity was evaluated as
$\kappa=\kappa_{\mathrm e}+\kappa_{\mathrm l}$, and the results
at 300~K are summarized in Table~\ref{tab:total}.
The total thermal conductivity is 68.6~W\,m$^{-1}$\,K$^{-1}$
for C15 and 21.7 and 19.1~W\,m$^{-1}$\,K$^{-1}$ along the
$a$ and $c$ axes of C36, respectively.
The electronic contribution accounts for approximately 89\%
of the total thermal conductivity of C15 and 91--93\% of that
of C36.
For C36, the electronic and total thermal conductivities depend
on the assumed electron relaxation time of 10~fs.

For comparison, Wang \textit{et al.} reported an electronic thermal conductivity of 158.3~W\,m$^{-1}$\,K$^{-1}$ along the $a$ axis of hcp Mg and a lattice thermal conductivity of 8.76~W\,m$^{-1}$\,K$^{-1}$ estimated using the Slack model~\cite{Wang2023}.
Their sum is 167.1~W\,m$^{-1}$\,K$^{-1}$.
Thus, both Laves phases have substantially lower thermal conductivities than hcp Mg.

With the electron relaxation times adopted here, the total
thermal conductivity of C15 is about three times the $a$-axis
value of C36.
Therefore, separate thermal conductivities should be assigned
to the C15 and C36 phases when evaluating the effective thermal
conductivity of Mg--Al--Ca alloy microstructures.

The increase in thermal conductivity of Mg--Al--Ca alloys after
heat treatment has been attributed mainly to purification of the
$\alpha$-Mg matrix through C15 precipitation~\cite{Kawamura2022,Inoue2023}.
The present results suggest that the higher thermal conductivity
of C15 compared with that of C36 may also contribute to the
enhanced thermal conductivity of the heat-treated alloys.
The morphology of the C15 precipitates and their coherency
with the $\alpha$-Mg matrix are known to evolve
during aging~\cite{Kashiwase2020}.
The possible influence of the interfacial structure on the
thermal conductivity has also been discussed
experimentally~\cite{Kawamura2022}.
A quantitative prediction of the alloy thermal conductivity
requires further information on the phase fractions,
microstructure, crystallographic orientations, interfacial
thermal resistance, and solute content of the $\alpha$-Mg matrix.

\section{Conclusions}
We have studied the phase stability and thermal transport of
Laves phases in Mg--Al--Ca alloys using first-principles calculations.
Cluster-expansion calculations showed that the fully relaxed C15 phase
is energetically favorable only near $\mathrm{CaAl_2}$, whereas the
ordered $\mathrm{CaAl_{1.25}Mg_{0.75}}$ configuration provides a low-energy model for C36.

At 300~K, the total thermal conductivity of C15 is approximately three
times that of C36. The electronic contribution accounts for about 90\%
of the total thermal conductivity in both phases. 
By decomposing the
electronic thermal conductivity as
$\kappa_{\mathrm e}^{\alpha\alpha}\simeq
C_{\mathrm e}\langle(v^\alpha)^2\rangle\tau$, we find that the higher
electronic thermal conductivity of C15 mainly originates from its larger
electron group velocities. An analogous decomposition of the lattice
thermal conductivity shows that both the larger heat-capacity-weighted
phonon group velocities and the longer effective phonon lifetime of
C15 contribute to its higher lattice thermal conductivity.
These results demonstrate that C15 and C36 should be treated as
distinct phases with different thermal conductivities when modeling
heat transport in Mg--Al--Ca alloys. They also suggest that C15
precipitation may contribute to the increase in thermal conductivity
observed after heat treatment.

\begin{acknowledgment}
We thank A. Wang, K. Yoshimi, S.-I. Inoue, T. Kiguchi, and Y. Kawamura for helpful discussions.
This work was supported by the Acquisition, Technology \& Logistics Agency (ATLA), Japan, through the Innovative Science and Technology Initiative for Security (Grant Number JPJ004596 and JPJ013268). Computational resources were also provided under the General Projects category by the Research Institute for Information Technology, Kyushu University.
This research was conducted in part using the Miyabi-G computational resources provided by the Multidisciplinary Cooperative Research Program at the Center for Computational Sciences, University of
Tsukuba.
\end{acknowledgment}

\bibliographystyle{jpsj}
\bibliography{librarytau}

\end{document}


\maketitle

\section{Cluster Expansion Calculations}
The A sites of the AB$_2$ Laves phases were occupied by Ca, while the
B sites were occupied by Al or Mg.
Cluster-expansion (CE) models~\cite{Sanchez1984,Connolly1983} were constructed separately for the C15, C36, and C14 parent lattices using \textsc{icet}~\cite{Angqvist2019}.
The lattice parameters and atomic positions of the parent lattices were fixed to those optimized for
CaAl$_2$ (C15), CaAl$_{1.25}$Mg$_{0.75}$ (C36), and CaMg$_2$ (C14). 
These compositions lie within the homogeneity ranges of the respective phases reported by Amerioun \textit{et al.}~\cite{Amerioun2003}. 
The training structures were calculated on these lattices without structural relaxation.
The total energies of the training structures were obtained from DFT calculations using Quantum ESPRESSO~\cite{Giannozzi2009,Giannozzi2017} with the GBRV ultrasoft pseudopotentials~\cite{Garrity2014}.
The $\mathbf{k}$-point meshes for the self-consistent field calculations were $6\times6\times6$ for C15 and $8\times8\times4$ for C36 and C14.
Gaussian smearing with a width of 0.02~Ry was used.

The B-site configurations were enumerated over the Ca(Al$_{1-x}$Mg$_x$)$_2$ composition range using the Hart--Forcade algorithm~\cite{hart2008algorithm, hart2009generating} as implemented in \textsc{icet}~\cite{Angqvist2019}.
The supercells contain 6 and 18 atoms for C15, 24 atoms for C36, and 12 and 24 atoms for C14.  
In the C15 structures, we used the primitive cell. 
For C15, all the enumerated configurations were calculated from first principles.
For C36 and C14, all the configurations were calculated except at intermediate compositions,
where the number of configurations is large.
At each of these compositions, five target energies were set at equal intervals between the lowest and highest energies predicted by a preliminary CE fitted to the configurations calculated beforehand.
The configuration whose predicted energy was closest to each target was then calculated. The cluster spaces contained pair, triplet, and quadruplet clusters with cutoff radii of 15, 6, and 6~\AA, respectively.
The effective cluster interactions were determined by automatic relevance determination regression as implemented in \textsc{icet}~\cite{Angqvist2019} after standardizing the correlation functions and mixing energies.

For a structure containing $N_{\mathrm{tot}}$ atoms, the formation energy per atom was calculated as
\begin{equation}
\Delta E_{\mathrm f}
=
\frac{
E_{\mathrm{tot}}
-N_{\mathrm{Ca}}E_{\mathrm{Ca}}^{\mathrm{bulk}}
-N_{\mathrm{Al}}E_{\mathrm{Al}}^{\mathrm{bulk}}
-N_{\mathrm{Mg}}E_{\mathrm{Mg}}^{\mathrm{bulk}}
}{N_{\mathrm{tot}}},
\label{eqS:formation_energy}
\end{equation}
where $E_{\mathrm{tot}}$ is the DFT total energy of the alloy structure,
$N_{\mathrm{Ca}}$, $N_{\mathrm{Al}}$, and $N_{\mathrm{Mg}}$ are the numbers of Ca, Al, and Mg atoms,
and $E_{\mathrm{Ca}}^{\mathrm{bulk}}$, $E_{\mathrm{Al}}^{\mathrm{bulk}}$, and $E_{\mathrm{Mg}}^{\mathrm{bulk}}$
are the total energies per atom of the elemental references.
The elemental reference states were fcc Ca, fcc Al, and hcp Mg.

The mixing energy per atom was defined with respect to the end members with the same Laves structure as
\begin{equation}
\Delta E_{\mathrm{mix}}
= \varepsilon(x) - (1-x)\,\varepsilon_{\mathrm{CaAl_2}} - x\,\varepsilon_{\mathrm{CaMg_2}},
\label{eqS:mixing_energy}
\end{equation}
where $\varepsilon(x)$ is the total energy per atom of a configuration with the Mg fraction $x$,
and $\varepsilon_{\mathrm{CaAl_2}}$ and $\varepsilon_{\mathrm{CaMg_2}}$ are those of the end members.

\begin{figure}[tb]
\centering
\includegraphics[width=0.65\linewidth]{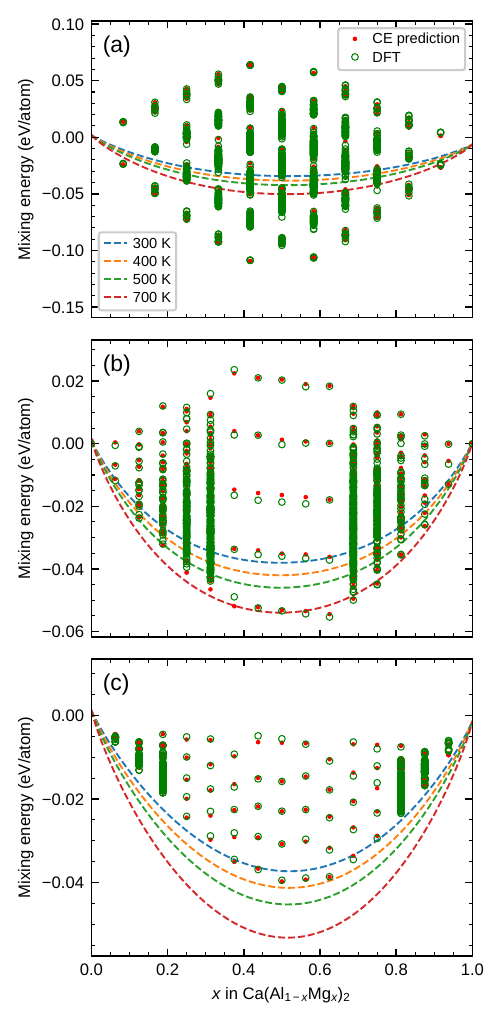}
\caption{(Color online) Mixing energies of the training structures of (a) C15, (b) C36, and (c) C14
Ca(Al$_{1-x}$Mg$_{x}$)$_2$ calculated by DFT (open circles) and predicted by the CE models (filled circles).
The dashed curves show the free energies of mixing of the random solid solutions at 300, 400, 500, and 700~K
given by Eq.~(\ref{eqS:gmix}).
The mixing energies were calculated without structural relaxation and are measured from those of CaAl$_2$ ($x = 0$) and CaMg$_2$ ($x = 1$) with the same structure.}
\label{figS:ce_dft}
\end{figure}

The disorder energy $\Delta E_{\mathrm{mix}}^{\mathrm{rand}}(x)$ is defined as the mixing energy of the random arrangement of Al and Mg on the B sites.
In the random arrangement, the correlation function of an $n$-body cluster is equal to the $n$th power of that of the point cluster, $1-2x$,
where the occupation variables are $+1$ for Al and $-1$ for Mg.
The disorder energy is therefore obtained from the CE as
\begin{equation}
\Delta E_{\mathrm{mix}}^{\mathrm{rand}}(x)
= J_{0} + \sum_{\alpha} m_{\alpha} J_{\alpha} (1-2x)^{n_{\alpha}},
\label{eqS:erand}
\end{equation}
where $J_{0}$ is the constant term, and $J_{\alpha}$, $m_{\alpha}$, and $n_{\alpha}$ are the effective cluster interaction, the multiplicity, and the number of sites of the cluster orbit $\alpha$, respectively.
The free energy of mixing of the random solid solution is evaluated as
\begin{equation}
\Delta G_{\mathrm{mix}}^{\mathrm{rand}}(x,T)
= \Delta E_{\mathrm{mix}}^{\mathrm{rand}}(x)
+ \frac{2}{3}k_{\mathrm B}T\left[x\ln x + (1-x)\ln(1-x)\right].
\label{eqS:gmix}
\end{equation}
The factor of 2/3 accounts for the fraction of B sites among all atoms.
The numbers of configurations and the accuracy of the CE models are listed in Table~\ref{tabS:ce_accuracy}.
The convex hulls are shown in Fig.~3 of the main text, and the CE predictions are compared with the DFT results in Fig.~\ref{figS:ce_dft},
together with $\Delta G_{\mathrm{mix}}^{\mathrm{rand}}$ at several temperatures.
Comparing the dashed curves with the lowest mixing energies of the training structures gives a rough estimate of the order--disorder transition temperature.
For C36, $\Delta G_{\mathrm{mix}}^{\mathrm{rand}}$ at 700~K reaches the lowest mixing energies [Fig.~\ref{figS:ce_dft}(b)].
For C15, it remains higher than the lowest mixing energies up to 700~K.
For C14, it is lower at all compositions at 400~K.

\begin{table}[b]
\caption{
Numbers of enumerated and DFT-calculated configurations, and $R^2$ values and root-mean-square errors (RMSE) of the CE models for the training structures. 
}
\label{tabS:ce_accuracy}
\centering
\footnotesize
\setlength{\tabcolsep}{4pt}
\renewcommand{\arraystretch}{1.15}
\begin{tabular}{lccc}
\hline\hline
& C15 & C36 & C14 \\
\hline
Enumerated configurations & 1572 & 3612 & 34366 \\
DFT training structures & 1572 & 891 & 967 \\
$R^2$ & 0.998 & 0.995 & 0.986  \\
RMSE (meV/atom) & 1.36 & 0.840 & 0.507 \\
\hline\hline
\end{tabular}
\end{table}

\section{Wannier Interpolation and Electronic Transport}
The electronic structures for the Wannier interpolation were calculated
with the norm-conserving pseudopotentials~\cite{Hamann2013,vanSetten2018}.
The structures were optimized by the BFGS method with
$16\times16\times16$ and $12\times12\times4$ $\mathbf{k}$-point meshes for the
six-atom primitive cell of C15 and the 24-atom unit cell of C36, respectively.
Gaussian smearing with a width of 0.01~Ry was used.
The structures were regarded as converged when the changes in the total
energy, the residual forces, and the pressure were less than $10^{-6}$~Ry,
$10^{-5}$~Ry/bohr, and 0.1~kbar, respectively.
The self-consistent field calculations were then performed with
$6\times6\times6$ (C15) and $12\times12\times4$ (C36)
$\mathbf{k}$-point meshes.
Gaussian smearing with a width of 0.02~Ry was used.
The Wannier functions were constructed from the non-self-consistent calculations with $8\times8\times8$ (C15) and $12\times12\times4$ (C36) $\mathbf{k}$-point meshes using Wannier90~\cite{Pizzi2020} with the SCDM initial projections~\cite{Damle2018}.
The numbers of Wannier functions were 34 (C15) and 120 (C36).
For C36, the lowest 56 bands, which originate from the Ca 3$s$3$p$ and
Mg 2$s$2$p$ semicore states, were excluded from the Wannierization.
The convergence of $\kappa_{\mathrm e}$, calculated with BoltzWann~\cite{Pizzi2014}, with respect to the interpolated $\mathbf{k}$-point mesh is summarized in Table~\ref{tabS:kmesh_convergence}.
The values on the densest grids differ from those on the next coarser grids by 1.0~W\,m$^{-1}$\,K$^{-1}$ or less, which is much smaller than the difference between C15 and C36.
\begin{table}[tb]
\caption{
Convergence of the electronic thermal conductivity with respect to
the interpolated $\mathbf{k}$-point mesh at 300~K.
All conductivities are in W\,m$^{-1}$\,K$^{-1}$.
}
\label{tabS:kmesh_convergence}
\centering
\footnotesize
\setlength{\tabcolsep}{5pt}
\renewcommand{\arraystretch}{1.15}
\begin{tabular}{lcc}
\hline\hline
\multicolumn{3}{l}{C15} \\
$\mathbf{k}$-point mesh & $\kappa_{\mathrm e}$ & \\
\hline
$25\times25\times25$ & 53.7 & \\
$60\times60\times60$ & 60.4 & \\
$80\times80\times80$ & 61.7 & \\
$100\times100\times100$ & 60.6 & \\
$120\times120\times120$ & 61.0 & \\
\hline
\multicolumn{3}{l}{C36} \\
$\mathbf{k}$-point mesh & $\kappa_{\mathrm{e},a}$ & $\kappa_{\mathrm{e},c}$ \\
\hline
$20\times20\times10$ & 17.9 & 17.0 \\
$54\times54\times15$ & 19.4 & 17.9 \\
$80\times80\times20$ & 19.7 & 16.7 \\
$100\times100\times31$ & 19.7 & 17.7 \\
\hline\hline
\end{tabular}
\end{table}

\section{Electron--Phonon Calculations for C15}
The maximally localized Wannier functions for the EPW calculations~\cite{Ponce2016,Lee2023} were constructed from the non-self-consistent calculation with the coarse $6\times6\times6$ $\mathbf{k}$-point mesh.
The number of Wannier functions was 28.
The convergence of the averaged relaxation time with respect to the
fine interpolation meshes is summarized in
Table~\ref{tabS:epw_convergence}.

\begin{table}[tb]
\caption{
Convergence of the averaged electron relaxation time of C15
CaAl$_2$ at 300~K with respect to the fine interpolation meshes.
}
\label{tabS:epw_convergence}
\centering
\footnotesize
\setlength{\tabcolsep}{5pt}
\renewcommand{\arraystretch}{1.15}
\begin{tabular}{lcc}
\hline\hline
$\mathbf{k}$-point mesh& $\mathbf{q}$-point mesh
& $\langle\tau\rangle$ (fs) \\
\hline
$18\times18\times18$ & $18\times18\times18$ & 11.95 \\
$24\times24\times24$ & $24\times24\times24$ & 11.93 \\
$30\times30\times30$ & $30\times30\times30$ & 11.73 \\
$60\times60\times60$ & $30\times30\times30$ & 11.98 \\
\hline\hline
\end{tabular}
\end{table}

\begin{figure}[tb]
\centering
\includegraphics[width=0.9\linewidth]{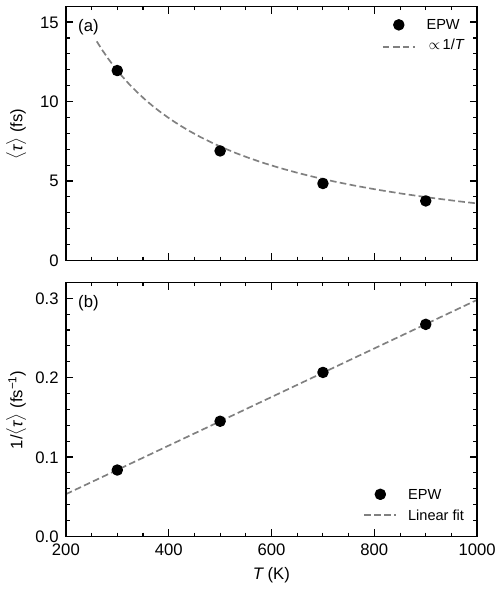}
\caption{Temperature dependence of (a) the averaged electron relaxation time
$\langle\tau\rangle$ of C15 CaAl$_2$ defined by Eq.~(9) of the main text and (b) its inverse.
The values were calculated on the $18\times18\times18$ fine $\mathbf{k}$- and $\mathbf{q}$-point meshes.
The dashed curves show (a) a $1/T$ dependence through the value at 300~K and (b) a linear fit.}
\label{figS:tau_T}
\end{figure}

The densest interpolation meshes yield $\langle\tau\rangle=11.98$~fs.
The averaged relaxation time was also calculated at 500, 700, and 900~K
on the $18\times18\times18$ fine $\mathbf{k}$- and $\mathbf{q}$-point meshes (Fig.~\ref{figS:tau_T}).
$\langle\tau\rangle$ decreases from 11.95~fs at 300~K to 3.74~fs at 900~K.
The inverse $1/\langle\tau\rangle$ increases linearly with temperature in this range [Fig.~\ref{figS:tau_T}(b)].

\section{Phonon and Lattice-Thermal-Transport Calculations}
The phonon calculations were performed with phono3py~\cite{Togo2015,Togo2023} using the GBRV ultrasoft
pseudopotentials~\cite{Garrity2014}.
The structures were optimized by the BFGS method with $8\times8\times8$
and $16\times16\times8$ $\mathbf{k}$-point meshes for the 24-atom unit cells
of C15 and C36, respectively.
Gaussian smearing with a width of 0.02~Ry was used.
The convergence threshold for the self-consistent field calculations was
$10^{-8}$~Ry.
The structures were regarded as converged when the changes in the total
energy were less than $10^{-5}$~Ry and the residual forces were less than
$10^{-5}$~Ry/bohr (C15) and $10^{-4}$~Ry/bohr (C36).
The forces in the 192-atom supercells were calculated with
$3\times3\times3$ (C15) and $3\times3\times1$ (C36) $\mathbf{k}$-point meshes.
The same smearing was used.
The convergence threshold for these calculations was $10^{-9}$~Ry.
For C15, all displacement pairs were included.
The convergence of the lattice thermal conductivity with respect to
the phonon $\mathbf{q}$-point mesh is summarized in
Table~\ref{tabS:qmesh_convergence}.

\begin{figure}[tb]
\centering
\includegraphics[width=0.9\linewidth]{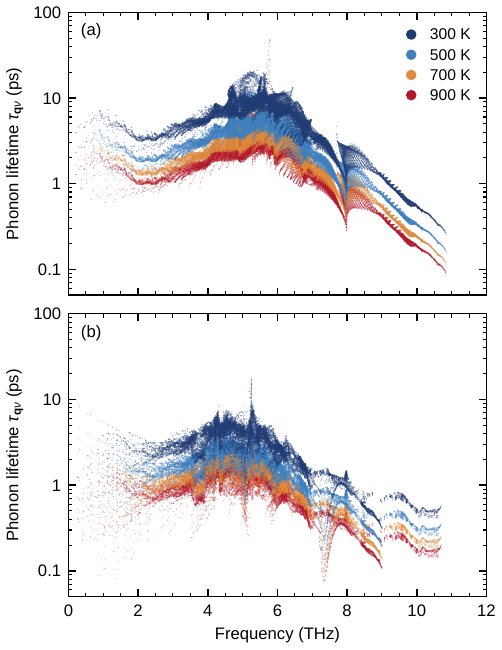}
\caption{(Color online) Mode-resolved phonon lifetimes $\tau_{\mathbf{q}\nu}$ of
(a) C15 CaAl$_2$ and (b) C36 CaAl$_{1.25}$Mg$_{0.75}$ at 300, 500, 700, and 900~K
as functions of frequency.
The lifetimes were calculated on the $23\times23\times23$ (C15) and $23\times23\times7$ (C36) $\mathbf{q}$-point grids.}
\label{figS:phonon_tau_T}
\end{figure}

\begin{table}[tb]
\caption{
Convergence of the lattice thermal conductivity with respect to the
phonon $\mathbf{q}$-point mesh at 300~K.
All conductivities are in W\,m$^{-1}$\,K$^{-1}$.
}
\label{tabS:qmesh_convergence}
\centering
\footnotesize
\setlength{\tabcolsep}{5pt}
\renewcommand{\arraystretch}{1.15}
\begin{tabular}{lcc}
\hline\hline
\multicolumn{3}{l}{C15} \\
$\mathbf{q}$-point mesh & $\kappa_{\mathrm l}$ & \\
\hline
$15\times15\times15$ & 7.48 & \\
$20\times20\times20$ & 7.61 & \\
$23\times23\times23$ & 7.64 & \\
\hline
\multicolumn{3}{l}{C36} \\
$\mathbf{q}$-point mesh & $\kappa_{\mathrm{l},a}$ & $\kappa_{\mathrm{l},c}$ \\
\hline
$15\times15\times5$ & 1.98 & 1.43 \\
$23\times23\times7$ & 1.97 & 1.44 \\
\hline\hline
\end{tabular}
\end{table}
Figure~\ref{figS:phonon_tau_T} shows the phonon lifetimes of C15 and C36 at 300, 500, 700, and 900~K.
The lifetimes decrease with increasing temperature over the whole frequency range.
The effective phonon lifetime $\tau_{\mathrm{eff}}$ [Eq.~(11) of the main text] decreases from 5.41~ps at 300~K to 1.73~ps at 900~K for C15
and from 2.50 to 0.80~ps for C36.
The ratio of $\tau_{\mathrm{eff}}$ between C15 and C36 remains about 2.2 in this temperature range.

\bibliographystyle{jpsj}
\bibliography{librarytau}